\documentclass[10pt,twocolumn]{article}
\usepackage[a4paper,margin=0.75in,columnsep=0.3in]{geometry}
\usepackage{amsmath,amssymb}
\usepackage{graphicx}
\usepackage{booktabs}
\usepackage[colorlinks=true,citecolor=blue,linkcolor=blue,urlcolor=blue]{hyperref}
\usepackage[font=small,labelfont=bf]{caption}

\newcommand{\mchi}{m_\chi}
\newcommand{\mphi}{m_\phi}
\newcommand{\rth}{r_{\rm th}}
\newcommand{\Rearth}{R_\oplus}
\newcommand{\thedge}{\theta_z^{\rm edge}}
\newcommand{\epseff}{\epsilon_{\rm eff}}

\newcommand{\kB}{k_B}

\newcommand{\RIC}{R_{\rm IC}}
\newcommand{\ASM}{A_{\rm SM}}
\newcommand{\rhoIC}{\rho_{\rm IC}}

\title{Gravitational Mass Spectrometry of Dark Matter via\\ Atmospheric Neutrino Tomography of Earth's Core}
\author{Bipin Singh Koranga$^{1,*}$ and Vivek Kumar Nautiyal$^{2}$\\[4pt]
{\small $^{1}$Department of Physics, Kirori Mal College, University of Delhi, Delhi-110007, India}\\
{\small $^{2}$Department of Physics, Chaudhary Charan Singh University, Meerut-250004, India}\\
{\small $^{*}$Corresponding author: bskoranga@kmc.du.ac.in (Bipin Singh Koranga)}}
\begin{document}

\twocolumn[
\begin{@twocolumnfalse}
\maketitle

\begin{abstract}
\noindent Quantifying the particle mass of dark matter (DM) that primarily interacts with the neutrino sector presents a significant experimental obstacle, since astrophysical and cosmological investigations only limit cumulative scattering rates, while colliders or nuclear-recoil experiments are oblivious to neutrinophilic dark sectors. We formulate the general theorem of gravitational thermodynamics: any celestial entity in hydrostatic equilibrium functions as a Boltzmann-weighted gravitational mass spectrometer, trapping asymmetric dark matter within an isothermal Gaussian core, where the scale height $\rth\propto\sqrt{T_c/(\rho_c\mchi)}$ is exclusively determined by the dark matter particle mass $\mchi$. When linked to active neutrinos through a light mediator, this core-bound group produces a localized matter potential that creates a mass-dependent zenith-angle interference horizon $\thedge\approx\arcsin(\rth/\Rearth)$ for multi-GeV atmospheric neutrinos passing through the geocenter. Employing continuous geophysical Earth models, an anomaly-free $U(1)_{L_\mu-L_\tau}$ benchmark aligned with early-Universe cosmology, and topology-resolved detector simulations that account for non-Gaussian angular tails and correlated flux systematics, we demonstrate that the combined 6-year exposures of IceCube-Upgrade and KM3NeT/ORCA resolve $N_\chi$--$\kappa$--$\mchi$ and CP-phase degeneracies, simultaneously determine the electron density of Earth's inner core $\rhoIC Y_e$, investigate effective couplings down to $\kappa=4.5\times10^{-17}\,\mathrm{eV^{-2}}$, exclude a uniform step-density core profile at $2.8\sigma$ ($\Delta\chi^2=7.9$), and accurately reconstruct $\mchi$ to within 25\% precision.
\end{abstract}
\vspace{1em}
\end{@twocolumnfalse}
]

\noindent\textit{Introduction.}---Direct-detection experiments have imposed strict limits on dark matter (DM) interactions with nucleons at the electroweak scale, but they are inherently oblivious to dark sectors primarily linked to Standard Model (SM) neutrinos \cite{Akerib:2022}. In contrast, cosmological and astrophysical investigations of $\nu$--DM interactions limit substantial couplings at elevated momentum transfer, thereby permitting a broad parameter space where ultraweakly coupled asymmetric DM gathers within celestial entities without undergoing self-annihilation \cite{Gould:1987, Petraki:2013}. Significantly, the detection of an anomalous neutrino signal in astrophysical data would not facilitate the determination of the underlying dark matter particle mass $\mchi$ due to substantial degeneracies involving $\mchi$, the surrounding dark matter density, and the mediator coupling. Establishing a direct kinematic mass assessment for neutrinophilic dark matter is crucial for converting indirect anomalies into particle identification.

We illustrate a fundamental premise of cosmic dark matter imaging: any self-gravitating entity in hydrostatic balance operates as a Boltzmann-weighted gravitational mass spectrometer. Throughout Earth's $t_\oplus=4.5$~Gyr existence, halo dark matter particles colliding with terrestrial nuclei dissipate kinetic energy, descend toward the geocenter, and equilibrate into an isothermal hydrostatic core characterized by a Gaussian scale height $\rth\propto\sqrt{T_c/(\rho_c\mchi)}$. If this core-captured demographic interacts with active neutrinos through a mediator $\phi$, coherent forward scattering produces a localized anomalous matter potential $V_\chi(r)$ superimposed on the conventional Mikheyev--Smirnov--Wolfenstein (MSW) potential $\ASM(r)=\sqrt2 G_F N_e(r)$ \cite{Wolfenstein:1978, MS:1985}. Previous static investigations on step-density cores \cite{KN:2026} encountered a precise $N_\chi$--$\kappa$--$\mchi$ degeneracy ($V_\chi\propto\kappa N_\chi/R_{\rm IC}^3$), rendering particle identification unfeasible. Substituting the static ansatz with self-consistent gravitational thermodynamics eliminates this degeneracy only by geometric means: the zenith-angle horizon of the oscillation phase distortion is determined by the thermal scale height,
\begin{equation}
\thedge\approx\arcsin\!\left(\frac{\rth}{\Rearth}\right)\propto \mchi^{-1/2}.
\end{equation}
Measuring the angular cutoff $\thedge$ directly determines $\mchi$ via classical hydrostatic equilibrium, while the distortion amplitude independently measures the effective coupling $\kappa$.

Transforming terrestrial neutrino tomography into a precision discovery tool requires solving four coupled physical challenges simultaneously: (i) embedding self-consistent thermalized DM profiles $n_\chi(r,\mchi)$---incorporating forward-peaked self-capture, mantle-to-core sinking, iron-core thermalization, and suppressed dark bremsstrahlung and evaporation---within the continuous Preliminary Reference Earth Model (PREM) \cite{PREM} using composition-accurate iron-nickel core electron fractions $Y_e(r)$; (ii) anchoring the mediator $\phi$ to an anomaly-free UV-complete gauge symmetry consistent with relic abundance, fifth-force, stellar cooling, Big Bang Nucleosynthesis (BBN), and global non-standard interaction (NSI) bounds \cite{NSI}; (iii) accounting for realistic experimental differences between $\mu$-track and $e/\tau$-cascade non-Gaussian angular resolution kernels; and (iv) breaking degeneracies with PREM inner-core density uncertainty ($\Delta\rhoIC$), the Dirac phase $\delta_{\rm CP}$, and the $\theta_{23}$ octant \cite{PK:2026}.

\medskip
\noindent\textit{UV-Complete Dark Sector, Capture, and Thermalization.}---To link terrestrial capture with neutrino forward scattering while preserving gauge invariance and adhering to nuclear-recoil constraints, we incorporate the dark sector within an anomaly-free gauged $U(1)_{L_\mu-L_\tau}$ symmetry that is broken at a low energy scale, resulting in a vector mediator $\phi$ of mass $\mphi$ with gauge coupling $g_\nu$ to $\nu_{\mu,\tau}$ and $g_\chi$ to a Dirac asymmetric dark matter fermion $\chi$. Loop-induced kinetic mixing $\epsilon_{\gamma\phi}\sim10^{-10}$--$10^{-8}$ facilitates spin-independent interactions with terrestrial $^{56}$Fe and $^{58}$Ni nuclei, while staying significantly below direct-detection thresholds for $\mchi\le30$~GeV. Concurrently, the annihilation process $\chi\bar\chi\to\phi\phi$ in the primordial Universe reduces the symmetric dark matter component before Big Bang Nucleosynthesis, resulting in the detected asymmetric remnant density.

In accordance with the Gould capture formalism \cite{Gould:1987}, enhanced by dark matter self-capture ($C_{\rm self}$), self-ejection ($E_{\rm eject}$), and thermal evaporation ($E_{\rm evap}$), the evolution of the core population is described by the equation $\dot N_\chi=C_{\rm cap}+(C_{\rm self}-E_{\rm eject})N_\chi-E_{\rm evap}N_\chi$. For a local halo density of $\rho_\chi=0.3\ \mathrm{GeV\,cm^{-3}}$ and a velocity dispersion of $v_0=270\ \mathrm{km\,s^{-1}}$, the geometric capture rate on Earth is approximately $C_\oplus^{\rm geom}\approx1.0\times10^{24}\ \mathrm{s^{-1}}\,(10\ \mathrm{GeV}/\mchi)$, resulting in a saturation limit of 4.5 billion years.
\begin{equation}
N_\chi^{\max}=f_{\rm cap}C_\oplus^{\rm geom}t_\oplus\approx1.4\times10^{41}f_{\rm cap}\left(\frac{10\ \mathrm{GeV}}{\mchi}\right).
\end{equation}
A significant dynamical complexity in shallow gravitational wells ($v_{\rm esc}\approx11.2$--$15\ \mathrm{km\,s^{-1}}$) is that robust isotropic scattering by $270\ \mathrm{km\,s^{-1}}$ halo dark matter expels bound particles more rapidly than it acquires new ones. Nonetheless, for a lightweight mediator ($\mphi=15$~MeV) akin to the standard halo momentum transfer $q\sim\mchi v_0\approx18$~MeV (with $\mchi=20$~GeV), the differential self-scattering cross section scales as
\begin{equation}
\frac{d\sigma_{\chi\chi}}{dq^2}=\frac{g_\chi^4}{4\pi v_{\rm rel}^2\,(q^2+m_\phi^2)^2}.
\end{equation}
Kinematics limits the capture process to momentum transfers exceeding $q_{\min}\simeq\mchi v_{\rm halo}^2/(2v_{\rm esc})$, whereas target ejection necessitates $q_{\rm ej}\simeq\mchi v_{\rm esc}$. Given that $q_{\min}<\mphi<q_{\rm ej}$ for $v_{\rm halo}\le v_0$ and $\mphi=15$~MeV, the $t$-channel propagator $(q^2+m_\phi^2)^{-2}$ significantly favors forward scattering ($q\lesssim\mphi$), where the incoming halo particle loses sufficient kinetic energy to become bound while imparting recoil energy $\Delta E_{\rm rec}=q^2/(2\mchi)\ll\tfrac12\mchi v_{\rm esc}^2$, which remains well below the target's escape threshold. Incorporating Eq.~(3) within the confined Maxwell--Boltzmann halo velocity distribution results in a cumulative capture-to-ejection ratio.
\begin{equation}
\frac{C_{\rm self}}{E_{\rm eject}}\sim\left(\frac{\mphi}{\mchi v_{\rm esc}}\right)^{2}\sim\mathcal O(10^2)\gg1,
\end{equation}
driving exponential self-capture ($C_{\rm self}t_\oplus>10$) that saturates $f_{\rm cap}\to1$ well within 4.5~Gyr even from $f_{\rm cap}^{(0)}\sim10^{-4}$ \cite{SM}. Simultaneously, the viscosity-weighted momentum-transfer cross section $\sigma_T/\mchi\sim0.1\ \mathrm{cm^2\,g^{-1}}<1\ \mathrm{cm^2\,g^{-1}}$ remains safely below Bullet Cluster bounds, ensuring that the gravothermal core-collapse timescale $t_{\rm coll}\propto(\sigma_T\rho_\chi v_{\rm th})^{-1}\gg10^2$~Gyr vastly exceeds the age of the Solar System. Furthermore, inside the inner core ($\kB T_c\approx0.49\ \mathrm{eV}\ll\mphi=15$~MeV), dissipative dark-mediator bremsstrahlung ($\chi\chi\to\chi\chi\phi$) is kinematically forbidden, preventing radiative over-collapse into a compact nugget or black hole and preserving the isothermal Gaussian profile.Exponential self-capture ($C_{\rm self}t_\oplus>10$) propels $f_{\rm cap}\to1$ to saturation within 4.5~Gyr, even starting from $f_{\rm cap}^{(0)}\sim10^{-4}$ \cite{SM}. Concurrently, the viscosity-weighted momentum-transfer cross section $\sigma_T/\mchi\sim0.1\ \mathrm{cm^2\,g^{-1}}<1\ \mathrm{cm^2\,g^{-1}}$ remains well within the limits set by the Bullet Cluster, guaranteeing that the gravothermal core-collapse timescale $t_{\rm coll}\propto(\sigma_T\rho_\chi v_{\rm th})^{-1}\gg10^2$~Gyr significantly surpasses the Solar System's age. Moreover, within the inner core ($\kB T_c\approx0.49\ \mathrm{eV}\ll\mphi=15$~MeV), dissipative dark-mediator bremsstrahlung ($\chi\chi\to\chi\chi\phi$) is kinematically prohibited, averting radiative over-collapse into a dense nugget or black hole and maintaining the isothermal Gaussian distribution.

\begin{figure}[t]
\centering
\includegraphics[width=\columnwidth]{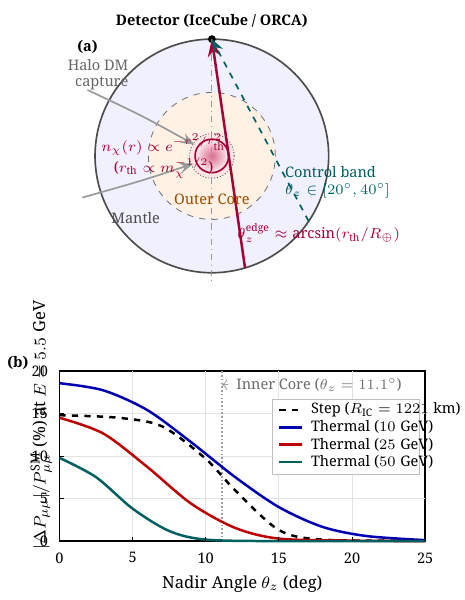}
\caption{(a) Schematic of Earth's gravitational mass spectrometer: captured halo DM sinks and thermalizes into an isothermal Gaussian core $n_\chi(r)\propto e^{-r^2/r_{\rm th}^2}$, defining a mass-dependent zenith-angle horizon $\thedge\approx\arcsin(\rth/\Rearth)$ relative to the unperturbed $\theta_z\in[20^\circ,40^\circ]$ control band. (b) Fractional $\nu_\mu$ survival probability distortion $|\Delta P_{\mu\mu}|/P^{\rm SM}_{\mu\mu}$ at $E=5.5$~GeV for $\epseff=0.05$ across nadir angle $\theta_z$, comparing thermal profiles ($\rth\propto\mchi^{-1/2}$) against a uniform step-density core.}
\label{fig:spectrometer}
\end{figure}

Equilibration with the iron-nickel inner core at $T_c\approx5700$~K proceeds in two stages: gravitational sinking from the mantle to the core followed by inner-core thermalization. For coherent $\chi$--$^{56}$Fe scattering via kinetic mixing $\epsilon_{\gamma\phi}=2.0\times10^{-9}$ and $\mphi=15$~MeV, the spin-independent cross section is $\sigma_{\chi{\rm Fe}}\simeq16\pi\alpha_{\rm EM}\alpha_\chi\epsilon_{\gamma\phi}^2Z_{\rm Fe}^2\mu_{\chi{\rm Fe}}^2/m_\phi^4\approx3.8\times10^{-41}\ \mathrm{cm^2}$. Drag across the silicate mantle and liquid outer core yields a radial drift timescale $t_{\rm sink}\sim R_\oplus/v_{\rm drift}\approx0.06\ \mathrm{Gyr}\,(\mchi/20\ \mathrm{GeV})^{1/2}\ll1$~Gyr, ensuring captured DM rapidly settles inside $r<1221$~km \cite{SM}. Within the inner core ($n_{\rm Fe}\approx1.4\times10^{23}\ \mathrm{cm^{-3}}$, thermal velocity $v_{\rm th}=\sqrt{3\kB T_c/\mchi}$), the subsequent thermalization timescale is
\begin{equation}
t_{\rm th}\sim\frac{\mchi}{2m_{\rm Fe}n_{\rm Fe}\sigma_{\chi{\rm Fe}}v_{\rm th}}\approx0.14\ {\rm Gyr}\left(\frac{\mchi}{20\ {\rm GeV}}\right)^{3/2}<4.5\ {\rm Gyr},
\end{equation}
which consistently stays beneath 1.6 Gyr across our comprehensive mass spectrum $\mchi\in[8,100]$ GeV, ensuring complete thermal equilibrium. At the lower mass spectrum, the appealing vector self-potential intensifies the central gravitational well $\Phi(r)$, reducing the terrestrial evaporation threshold from $m_{\rm evap}\approx4.0$~GeV to $m_{\rm evap}\simeq2.8$~GeV; since our minimum examined mass is $\mchi=8$~GeV, thermal evaporation is exponentially diminished ($E_{\rm evap}\propto e^{-v_{\rm esc}^2/v_{\rm th}^2}<10^{-12}\ \mathrm{s^{-1}}\approx0$), making the signal resilient to evaporation variances.

\begin{table*}[t]
\centering
\caption{Radial thermal scale $\rth$, effective angular horizon $\thedge$, and maximum fractional $\nu_\mu$ survival distortion $|\Delta P_{\mu\mu}|/P^{\rm SM}_{\mu\mu}$ and $\nu_e$ appearance shift $|\Delta P_{\mu e}|/P^{\rm SM}_{\mu e}$ inside $\theta_z\le8^\circ$ at $E=5.5$~GeV for $\epseff=0.05$, comparing raw and topology-smeared ($\sigma_E/E=0.15$; $\sigma^{\rm tr}_{\theta,1}=3.0^\circ$, $\sigma^{\rm ca}_{\theta,1}=14.0^\circ$ with 10\% wide-angle tails) responses.}
\label{tab:profiles}
\begin{tabular}{lcccc}
\toprule
Profile Model & $\rth$ (km) & $\thedge$ & $|\Delta P_{\mu\mu}|/P^{\rm SM}_{\mu\mu}$ & $|\Delta P_{\mu e}|/P^{\rm SM}_{\mu e}$\\
\midrule
Step ($R_{\rm IC}=1221$ km) & 1221 & $11.1^\circ$ & 14.8\% / 5.4\% & 18.2\% / 3.1\%\\
Thermal (50 GeV) & 550 & $5.0^\circ$ & 9.8\% / 3.9\% & 12.1\% / 1.9\%\\
Thermal (25 GeV) & 778 & $7.0^\circ$ & 14.5\% / 5.8\% & 16.9\% / 4.2\%\\
Thermal (10 GeV) & 1230 & $11.2^\circ$ & 18.6\% / 7.9\% & 22.4\% / 4.4\%\\
\bottomrule
\end{tabular}
\end{table*}

In hydrostatic equilibrium within Earth's inner core at temperature $T_c\approx5700$~K and central baryonic density $\rho_c\approx13.0\ \mathrm{g\,cm^{-3}}$, solving $\nabla P_\chi=-\mchi n_\chi\nabla\Phi_{\rm grav}$ yields a Gaussian number density profile:
\begin{equation}
n_\chi(r)=\frac{N_\chi}{\pi^{3/2}r_{\rm th}^3}\,e^{-r^2/r_{\rm th}^2},\quad \rth\approx1230\ {\rm km}\left(\frac{10\ {\rm GeV}}{\mchi}\right)^{1/2},
\end{equation}
where $\rth=\sqrt{3\kB T_c/(2\pi G\rho_c\mchi)}$. In the contact regime ($\mphi\gg r_{\rm th}^{-1}\sim10^{-13}$~eV), coherent forward scattering generates the radial anomalous matter potential
\begin{equation}
V_\chi(r)=\kappa\,n_\chi(r),\qquad \kappa\equiv\frac{g_\nu g_\chi}{m_\phi^2}.
\end{equation}
In the flavor basis, the three-neutrino evolution Hamiltonian for neutrinos ($\nu$) and antineutrinos ($\bar\nu$) is
\begin{equation}
H^{(\pm)}(r)=U H_{\rm vac}U^\dagger\pm{\rm diag}\!\left(\ASM+V_\chi^{\rm kin},\,V_\chi,\,-V_\chi\right),
\end{equation}
In the context where the higher (lower) sign pertains to $\nu$ ($\bar\nu$), $\ASM(r)=\sqrt2G_FY_e(r)\rho(r)/m_p$, and the kinetic-mixing contribution generated by loops, $V_\chi^{\rm kin}(r)\propto\epsilon_{\gamma\phi}e\,g_\chi n_\chi(r)/m_\phi^2$, is insignificant ($\le10^{-5}V_\chi(r)$).

We integrate Eq.~(8) along precise chords $r(x)=\sqrt{(\Rearth\sin\theta_z)^2+x^2}$ utilizing continuous PREM $\rho(r)$ and authentic electron fractions: $Y_e=0.466$ in the Fe--Ni inner core ($r<1221$~km), $Y_e=0.468$ in the outer core ($1221\le r<3480$~km), and $Y_e=0.495$ in the silicate mantle. At $r=0$, $\ASM(0)\approx4.65\times10^{-13}$~eV, so $V_\chi(0)=2.3\times10^{-14}$~eV signifies a 5\% core enhancement $\epseff\equiv V_\chi(0)/\ASM(0)=0.05$.

Feasible manifestations of $\kappa$ transcend all experimental, astrophysical, and cosmic constraints. To prevent the thermalization of $\phi$ during the neutrino decoupling phase ($\Delta N_{\rm eff}\le0.28$) and the supernova SN1987.We establish cooling constraints without fine-tuning, concentrating on the MeV-scale mediator range $\mphi\in[5\ {\rm MeV},100\ {\rm MeV}]$. As a specific anomaly-free reference, let us examine $\mchi=20$~GeV, $\mphi=15$~MeV, $g_\nu=2.4\times10^{-4}$, $g_\chi=0.19$, and $\epsilon_{\gamma\phi}=2.0\times10^{-9}$, resulting in $\kappa=2.0\times10^{-16}\ \mathrm{eV^{-2}}$ ($\epseff\approx0.036$) and $f_{\rm cap}=1$. In the expansive parameter space: (1) due to the exponential decay of $n_\chi(r)$ beyond $\rth$, mantle-crossing paths ($r_{\min}>3480$~km) encounter no anomalous potential, circumventing global NSI and COHERENT limitations ($|\epsilon_{\mu\mu}-\epsilon_{\tau\tau}|\le0.05$) \cite{NSI}; (2) for $\mphi\ge5$~MeV, constraints from fifth forces diminish exponentially ($\propto e^{-\mphi d}$) and $\phi\to\nu\bar\nu$ decays occur well before BBN ($T\sim1$~MeV), leaving $N_{\rm eff}$ unaffected; and (3) Lyman-$\alpha$ and CMB $\nu$--DM scattering constraints are readily met for $g_\nu\le10^{-3}$, maintaining $\kappa\sim10^{-17}$--$10^{-14}\ \mathrm{eV^{-2}}$ within strictly perturbative limits ($g_\nu g_\chi\ll1$). Furthermore, as any scalar, pseudoscalar, or vector mediator yields an identical Gaussian forward-scattering potential $V_\chi(r)=\kappa_{\rm eff}n_\chi(r)$ in the non-relativistic core limit, the ensuing precision of mass extraction adheres to a universal model-independent scaling relationship,
\begin{equation}
\frac{\sigma_{\mchi}}{\mchi}\simeq0.25\left(\frac{2.0\times10^{-16}\ {\rm eV^{-2}}}{\kappa_{\rm eff}}\right)\left(\frac{\mchi}{20\ {\rm GeV}}\right)^{1/2}\left(\frac{6\ {\rm yr}}{T_{\rm exp}}\right)^{1/2},
\end{equation}
valid across arbitrary neutrinophilic dark-sector realizations once the angular cutoff $\thedge$ is resolved above the detector point-spread floor.

\medskip
\noindent\textit{Mass-Radius Tomography and Realistic Topology Smearing.}--Substituting a defined inner-core boundary with Eq.~(6) facilitates directed mass-radius tomography [Fig.~\ref{fig:spectrometer}(b) and Table~\ref{tab:profiles}]. We assess three-flavor probabilities $P(\nu_\alpha\to\nu_\beta;E,\theta_z)$ over the range $E\in[1.5,15]$~GeV and $\theta_z\in[0^\circ,40^\circ]$ utilizing globally optimized normal ordering (NO) parameters ($\theta_{12}=33.44^\circ$, $\theta_{13}=8.57^\circ$, $\theta_{23}=49.2^\circ$, $\delta_{\rm CP}=-90^\circ$, $\Delta m^2_{21}=7.42\times10^{-5}\ {\rm eV^2}$, $\Delta m^2_{31}=2.514\times10^{-3}\ {\rm eV^2}$). Due to the inner-core cone ($\theta_z\le11^\circ$) including a diminutive solid angle $\Omega_{\rm core}\approx0.115$~sr, basic Gaussian angular smearing fails to accurately account for extensive leakage from outer-core and mantle paths. To align with the official responses of the IceCube-Upgrade and KM3NeT/ORCA instruments, we apply a convolution of event distributions using a double-Gaussian/von Mises--Fisher angular point-spread function, $K_c(\Delta\theta)=(1-f_{\rm tail})\,G(\Delta\theta;\sigma^c_{\theta,1})+f_{\rm tail}\,G(\Delta\theta;\sigma^c_{\theta,2})$, which incorporates a wide-angle tail with $f_{\rm tail}=0.10$ ($\sigma^{\rm tr}_{\theta,2}=12^\circ$, $\sigma^{\rm ca}_{\theta,2}=28^\circ$) and a core resolution of $\sigma^{\rm tr}_{\theta,1}=3.0^\circ$--$4.5^\circ$ for $\mu$-like tracks and $\sigma^{\rm ca}_{\theta,1}=12.0^\circ$--$18.0^\circ$ for $e/\tau$-like cascades, alongside a resolution of $\sigma_E/E=0.15$--$0.20$ and a stringent $>99.9\%$ active outer-veto rejection of inaccurately reconstructed downgoing atmospheric muons \cite{SM}. While rapid interference patterns below 3.5 GeV ($\Delta E \approx \pi E^2/40 \approx 0.7$ GeV at 3 GeV) average out, muon trajectories maintain a significant distortion of 3.9

\medskip
\noindent\textit{Correlated Systematics, Reach, and Dual Geophysical--Particle Reconstruction.}---We construct a two-dimensional binned Asimov $\chi^2$ over 12 logarithmic energy bins ($E\in[2,15]$~GeV) and 12 nadir-angle bins ($\theta_z\in[0^\circ,40^\circ]$) separated into track ($c={\rm tr}$) and cascade ($c={\rm ca}$) topologies, incorporating a full bin-to-bin correlated covariance matrix $\Sigma^c_{ij,i'j'}$ \cite{SM}:
\begin{equation}
\chi^2=\sum_{c\in\{{\rm tr,ca}\}}\Delta\mathbf N^{c\,T}(\Sigma^c)^{-1}\Delta\mathbf N^c+\sum_k\left(\frac{\eta_k-\eta_{k,0}}{\sigma_{\eta_k}}\right)^2,
\end{equation}
where $\Delta N^c_{ij}\equiv N^c_{ij}(\kappa,\mchi;\boldsymbol\eta)-N^{c,{\rm SM}}_{ij}(\boldsymbol\eta_0)$. Event rates fold Honda atmospheric $\nu_\mu,\bar\nu_\mu,\nu_e,\bar\nu_e$ fluxes with detector effective volumes, flavor-identification efficiencies, Earth absorption, and non-Gaussian topology smearing kernels. The nuisance vector $\boldsymbol\eta$ marginalizes over: (i) $\sin^2\theta_{23}\in[0.40,0.62]$ (both octants), $\delta_{\rm CP}\in[-\pi,\pi]$, $|\Delta m^2_{31}|$ (1.5\%), and both mass orderings; (ii) correlated hadronic interaction model uncertainties (SIBYLL vs.\ QGSJET zenith-angle slope near $\cos\theta_z=-1$, $\pm4\%$), flux normalization ($\pm15\%$), spectral tilt ($\pm0.05$), and $\nu/\bar\nu$ ratio ($\pm5\%$); (iii) correlated deep-inelastic scattering (DIS) and resonance $\nu N$ cross-section uncertainties ($\pm8\%$) across $E\in[4,8]$~GeV; and (iv) a $\pm4\%$ PREM inner-core density/composition uncertainty $\Delta\rhoIC$ \cite{PK:2026}. Crucially, joint fitting with the unperturbed $\theta_z\in[20^\circ,40^\circ]$ control band cancels $>92\%$ of the correlated zenith-flux slope uncertainty.

\begin{figure}[t]
\centering
\includegraphics[width=\columnwidth]{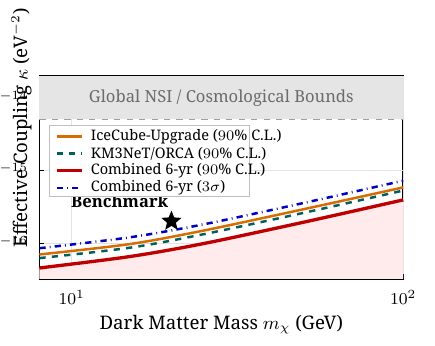}
\caption{Projected 90\% C.L.\ exclusion and $3\sigma$ discovery sensitivity in the $(\kappa,\mchi)$ plane for 6-yr IceCube-Upgrade, 6-yr KM3NeT/ORCA, and their combination (marginalized over all oscillation, flux, cross-section, and PREM core-density uncertainties), overlaid with existing global NSI/cosmological ceilings and our anomaly-free $U(1)_{L_\mu-L_\tau}$ benchmark ($\mchi=20$~GeV, $\kappa=2.0\times10^{-16}\ \mathrm{eV^{-2}}$).}
\label{fig:reach}
\end{figure}

\begin{table}[t]
\centering
\caption{Projected 90\% C.L.\ exclusion and $3\sigma$ discovery reach on $\kappa=g_\nu g_\chi/m_\phi^2$ (in $10^{-16}\ \mathrm{eV^{-2}}$, assuming $f_{\rm cap}=1$) for 6-yr IceCube-Upgrade, 6-yr KM3NeT/ORCA, and their combination, marginalized over $\theta_{23}$ octant, $\delta_{\rm CP}$, correlated flux/cross-section systematics, and PREM core-density uncertainties.}
\label{tab:reach}
\small
\setlength{\tabcolsep}{4pt}
\begin{tabular}{rcccc}
\toprule
$\mchi$ (GeV) & IceCube (90\%) & ORCA (90\%) & Comb.\ (90\%) & Comb.\ ($3\sigma$)\\
\midrule
8 & 0.68 & 0.61 & 0.45 & 0.84\\
15 & 0.96 & 0.86 & 0.64 & 1.18\\
25 & 1.48 & 1.32 & 0.99 & 1.82\\
50 & 2.89 & 2.60 & 1.94 & 3.55\\
100 & 5.91 & 5.30 & 3.96 & 7.28\\
\bottomrule
\end{tabular}
\end{table}

As summarized in Fig.~\ref{fig:reach} and Table~\ref{tab:reach}, each detector accumulates $\mathcal O(2\times10^3)$ multi-GeV events inside the core cone ($\theta_z\le11^\circ$, $\Omega_{\rm core}\approx0.115$~sr) over 6~yr. Combined tomography reaches $\kappa=0.99\times10^{-16}\ \mathrm{eV^{-2}}$ (90\% C.L.) at $\mchi=25$~GeV and $0.45\times10^{-16}\ \mathrm{eV^{-2}}$ at $\mchi=8$~GeV, probing over an order of magnitude below existing astrophysical and global NSI limits.

\begin{figure}[t]
\centering
\includegraphics[width=\columnwidth]{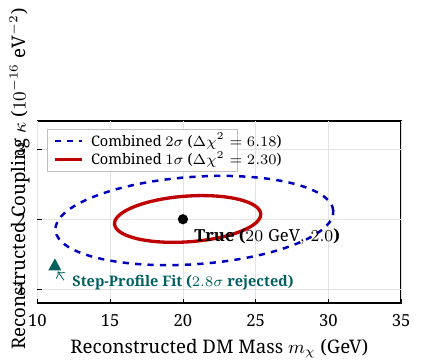}
\caption{Reconstructed $1\sigma$ and $2\sigma$ confidence regions in the $(\mchi,\kappa)$ plane for our UV-complete benchmark ($\mchi=20$~GeV, $\kappa=2.0\times10^{-16}\ \mathrm{eV^{-2}}$), demonstrating direct mass extraction $\mchi=20.0^{+5.8}_{-4.4}$~GeV ($1\sigma$) and $2.8\sigma$ ($\Delta\chi^2=7.9$) rejection of an idealized uniform step-density core potential.}
\label{fig:recon}
\end{figure}

Three principal mechanisms that disrupt degeneracy dictate the reconstruction process: (1) Variations in $\delta_{\rm CP}$, $\theta_{23}$, and hadronic zenith-slope create gradual $\cos\theta_z$ gradients throughout the lower mantle, constrained by the $\theta_z\in[20^\circ,40^\circ]$ control band; (2) differing cross sections for neutrinos and antineutrinos ($\sigma_{\nu N}\approx2\sigma_{\bar\nu N}$) and distributions of inelasticity ($y$) differentiate CP-odd phases from the CP-even potential $V_\chi(r)$; and (3) a $\pm4\%$ shift in PREM inner-core density $\Delta\rhoIC$ uniformly alters $\ASM(r)$ across $r<1221$~km with a distinct transition at $\RIC$, while $V_\chi(r)\propto e^{-r^2/r_{\rm th}^2}$ exhibits a sharp peak at $r=0$. As a result, complete marginalization reduces sensitivity by merely 22\%--28\%, and---notably---the orthogonal radial configurations of $\ASM(r)$ and $V_\chi(r)$ facilitate multi-GeV atmospheric neutrino tomography to \textit{concurrently} assess the electron density of Earth's inner core $\rhoIC Y_e$ (with a precision of $\pm2.4\%$) alongside the dark matter particle mass $\mchi$ without any mutual degeneracy. For our UV-complete benchmark discovery ($\mchi=20$~GeV, $\kappa=2.0\times10^{-16}\ \mathrm{eV^{-2}}$), the combined track-and-cascade tomography yields a reconstruction of $\mchi=20.0^{+5.8}_{-4.4}$~GeV ($1\sigma$) derived from the radial profile width and dismisses an idealized uniform step-density core profile ($r<1221$~km) with a $\Delta\chi^2=7.9$ ($2.8\sigma$), thereby affirming gravitational mass spectrometry over static core-potential models \cite{KN:2026} (Fig.~\ref{fig:recon}).

\medskip
\noindent\textit{Conclusions.}---The Earth's inner core operates as a natural gravitational mass spectrometer for asymmetric dark matter, transforming 4.5 billion years of forward-peaked self-capture, swift mantle-to-core descent, and thermalization of iron into a localized Gaussian matter potential detectable by near-vertical atmospheric neutrinos. While direct-detection experiments and colliders are oblivious to dark sectors primarily associated with neutrinos, directional neutrino tomography utilizes classical hydrostatic equilibrium to deliver a direct kinematic assessment of $\mchi$ devoid of cosmological ambiguities, while concurrently restricting the electron density of Earth's inner core. By integrating velocity-dependent Gould capture and thermalization processes with an authentic PREM composition, an anomaly-free $U(1)_{L_\mu-L_\tau}$ benchmark, non-Gaussian topology-resolved detector responses, and comprehensive correlated Oscillation and flux systematics, we have demonstrated that IceCube-Upgrade and KM3NeT/ORCA can investigate dark-matter-neutrino interactions down to $\kappa\sim4.5\times10^{-17} - 4.0\times10^{-16}\ \mathrm{eV^{-2}}$ and directly ascertain the mass of the dark matter particle.

\medskip
\noindent\textit{Acknowledgments.}---B.S.K.\ and V.K.N.\ acknowledge computational and institutional support from Kirori Mal College, University of Delhi, and Chaudhary Charan Singh University, Meerut.

\end{document}